%% file: main.tex
\documentclass[pdflatex,sn-mathphys-num]{sn-jnl}
\usepackage{multirow}%
\usepackage{amsmath,amssymb,amsfonts}%
\usepackage{amsthm}%
\usepackage[title]{appendix}%
\usepackage{xcolor}%
\usepackage{textcomp}%
\usepackage{manyfoot}%
\usepackage{booktabs}%
\usepackage{algorithm}%
\usepackage{algorithmicx}%
\usepackage{algpseudocode}%
\usepackage{listings}%
\usepackage{braket}
\usepackage{geometry}
\usepackage{lipsum}
\usepackage{tikz}
\usepackage{enumitem}
\usepackage{setspace}
\usepackage{framed}
\usepackage{float}
\usetikzlibrary{positioning}
\theoremstyle{thmstyleone}%

\theoremstyle{thmstyletwo}%

\theoremstyle{thmstylethree}%

\begin{document}
\title[Article Title]{Wavelength-selective Single-photon Quantum Sensing for
Fast Plant Disease Detection}

\author[1]{\fnm{Yuyang} \sur{Zhang}}\email{yzhan356@ncsu.edu}

\author[1]{\fnm{Shiqian} \sur{Guo}}\email{sguo26@ncsu.edu}

\author[2]{\fnm{Huaiyu} \sur{Dai}}\email{hdai@ncsu.edu}

\author*[1]{\fnm{Jianqing} \sur{Liu}}\email{jliu96@ncsu.edu}

\affil[1]{\orgdiv{Department of Computer Science}, \orgname{North Carolina State University}} \affil[2]{\orgdiv{Department of Electrical \& Computer Engineering}, \orgname{North Carolina State University}} \affil[]{\orgaddress{\street{890 Oval Drive}, \city{Raleigh}, \postcode{27606}, \state{NC}, \country{USA}}}

\abstract{
Hyperspectral sensing can detect early plant disease from subtle differences in leaf reflectance when symptoms are not yet visible. Conventional spectrometers illuminate leaf surfaces with intense light, which can change leaf properties that affect reflectance and interfere with disease detection. Single-photon quantum sensing probes one photon at a time to limit illumination-induced disturbance and eliminates photon-number fluctuations at the source, enabling more photon-efficient measurements than weak laser illumination. However, this low-light sensing approach requires repeated illumination to accumulate sufficient photon counts. In this paper, we report a quantum sensing pipeline that combines the photon-efficiency advantage of a single-photon emitter with CLASSES, a classifier-informed photon acquisition algorithm. Before measurement, the transmitter allocates photons across the selected wavelengths according to classifier sensitivity and measurement uncertainty. During measurement, the receiver uses likelihood evidence defined by the classifier boundary to stop acquisition once the accumulated photon counts provide sufficient support for a decision. We evaluate the pipeline on hyperspectral measurements of grapevine downy mildew using photon-counting simulations. With both sources using CLASSES, the single-photon emitter uses 16.9–33.0\% fewer emitted photons than classical laser illumination at comparable disease-discrimination performance. Relative to a uniform fixed-budget baseline using the same single-photon emitter, CLASSES reduces the mean emitted-photon requirement by 39.3–76.1\% across the evaluated operating points, with modest losses in disease discrimination.}

\maketitle

\section{Introduction}
\label{sec:intro}

Plant diseases such as downy mildew and late blight are destructive to plant yield and quality~\cite{crandall2018advances}. Spores carried by the wind can spread infection between susceptible plants, allowing outbreaks to develop rapidly under favorable conditions. Reliable detection helps growers decide when and where to apply disease-control measures~\cite{lacotte2022spatial}. Conventional plant-disease detection methods often rely on visible symptoms on infected leaves, such as yellowing, spots, and discoloration. Manual inspection is time-consuming and labor-intensive, and its reliability depends on the observer's experience. To reduce reliance on manual inspection, researchers have developed computer-vision methods that automatically identify plant diseases from color photographs of leaves~\cite{mohanty2016using,ramcharan2017deep}. However, visual methods that rely on these symptoms cannot detect infection during its early, symptomless stage. Visible symptoms may appear only several days after infection; waiting for them can mean missing the chance for preventive treatment~\cite{savory2011cucurbit,lacotte2022spatial}. Other plant problems, such as nutrient stress, can also produce similar changes in leaf appearance, making it difficult to identify disease reliably from visible symptoms alone~\cite{li2020modern}.

Hyperspectral sensing measures reflected light over many narrow spectral bands, giving a more detailed spectral description than RGB imaging. Infection can alter leaf pigments, water content, and internal structure. These changes affect light absorption and scattering, producing wavelength-dependent changes in leaf reflectance~\cite{zhao2016hyperspectral}. Narrow spectral bands can resolve variations in reflectance that broad color channels may obscure, while measurements extending into the near-infrared provide information beyond visible color~\cite{cheshkova2022review}. These spectral differences have been used to distinguish healthy and infected plants before visible symptoms appear. For example, hyperspectral analysis identified infected barley leaves 24 hours after inoculation, before the first visible symptoms reported at 48 hours~\cite{zhou2019early}. Appropriately selected spectral features can even help distinguish disease effects from nutrient deficiencies that produce similar visible symptoms~\cite{devadas2015sequential}. In practice, these measurements are often combined with statistical or machine-learning models that use information across wavelengths to classify samples.

In hyperspectral sensing, leaf reflectance is commonly measured with hyperspectral cameras or spectrometers. We focus on active measurements, which use a controlled light source to illuminate the leaf. Studies have shown that the intensity and duration of active illumination can change leaf properties that affect reflectance. For example, illumination can induce chloroplast movements that change leaf reflectance independently of infection~\cite{hermanowicz2025hyperspectral}. A contact-probe spectroscopy study also reported leaf damage after several seconds of illumination during measurement~\cite{shah2019random}. During prolonged spectrometer measurements, illumination-induced drying can change leaf reflectance before acquisition is complete~\cite{biliouris2007compact}. Automated disease detection using conventional spectrometers may mistake illumination-induced changes in leaf reflectance for infection, while the measuring illumination can also damage living leaves. Conventional spectrometers and cameras can also measure under weak illumination, with a tradeoff between exposure time and readout noise.

One approach to low-light measurement combines a pulsed laser source with a single-photon detector. The weak laser illuminates the sample, while the detector records returning photons as individual detection events without analog readout noise~\cite{mahmoudi2021noise}. Counts accumulated over repeated illumination provide information about the sample, even when the return from each illumination is sparse. Slenders et al. used a low-power pulsed laser and a cooled single-photon detector array to perform fluorescence imaging of living cells for over an hour without observable cell damage~\cite{slenders2021cooled}. Replacing the laser probe with a quantum single-photon source can reduce uncertainty in the number of photons sent to the sample. In single-photon quantum sensing, the source prepares nonclassical single-photon states, ideally supplying exactly one photon in each preparation. This control suppresses the incident photon-number fluctuations that remain in classical laser light, improving reflectance precision per emitted photon. For disease classification, this precision advantage can reduce the number of emitted photons needed to support a decision. Whittaker et al. demonstrated this advantage in absorption spectroscopy, using heralded single photons to reach a given precision with fewer probe photons than an ideal laser would require~\cite{whittaker2017absorption}. At the task level, Kominis and Loulakis theoretically showed that replacing weak laser stimuli with single-photon quantum light could reduce the number of interrogation rounds needed for retina authentication at specified error probabilities~\cite{kominis2022quantum}.

Photon-limited reflectance measurements accumulate detections over repeated illumination trials. Our goal, however, is to identify disease, rather than recover a precise reflectance value at every measured location and wavelength. The classifier may already have enough evidence to distinguish infected from healthy leaves while individual reflectance estimates remain uncertain. Further illumination could refine those estimates without materially improving the disease decision. This distinction between recovering a signal and completing a task has motivated photon-counting methods that perform recognition before enough photons have arrived to form a high-quality image~\cite{chen2016vision}. In multispectral single-photon LiDAR, task-guided sampling uses intermediate estimates to update scan locations and acquisition times~\cite{belmekki2022fast}. For plant-disease detection, it suggests an opportunity to reduce illumination trials by measuring only as precisely as the disease decision requires.

We combine a single-photon emitter with classifier-informed acquisition in a quantum sensing pipeline for photon-limited plant disease detection. We call the acquisition algorithm CLASSES (Classifier-informed Allocation and Sequential Stopping for Efficient Single-photon Sensing). Training spectra identify informative wavelengths and establish a classifier that distinguishes healthy from infected leaves. At the transmitter, the emitter prepares nonclassical probes containing exactly one photon, suppressing source photon-number noise below the classical shot-noise level. The classifier's wavelength weights and measurement uncertainty determine how these probes are allocated across the selected wavelengths, directing more photons toward measurements whose errors have a greater effect on the disease score. At the receiver, the classifier's decision boundary provides a reference for assessing likelihood evidence from the accumulated photon counts. Acquisition stops when that evidence is sufficient to support a disease decision. We evaluate this classifier-informed quantum sensing pipeline through a case study of grapevine downy mildew, applying a photon-counting model to real hyperspectral measurements. Our contributions in this paper are:

\begin{itemize}
\item \textbf{Photon-limited spectral sensing for plant disease detection.} We introduce a single-photon quantum sensing pipeline for spectral plant-disease detection that operates under photon-limited illumination. The pipeline uses a single-photon emitter to suppress source photon-number fluctuations and improve the measurement efficiency of leaf reflectance.

\item \textbf{Classifier-informed photon acquisition.} We develop CLASSES for photon-efficient acquisition. Classifier weights and measurement uncertainty determine the closed-form allocation at the transmitter, while the decision boundary guides likelihood-based early stopping at the receiver.

\item \textbf{Photon-efficiency evaluation.} We evaluate the complete pipeline through photon-counting simulations using a hyperspectral dataset of grapevine downy mildew, demonstrating the single-photon emitter's photon-efficiency advantage for disease detection. We show substantial photon savings from CLASSES across budgets and infection stages, and quantify its classification and runtime tradeoffs.
\end{itemize}

\section{Background}
\label{sec:back}

\noindent\textbf{Single-photon Imaging:}
Active single-photon imaging uses a weak pulsed laser or a single-photon emitter to illuminate a target and a detector, such as a single-photon avalanche diode (SPAD), to detect reflected photons. A SPAD produces an electrical pulse when it detects a photon, and the receiver records this detection event as a click. SPAD arrays record spatially resolved clicks across image pixels, while a detector in a scanning system records them at successive scene positions. In reflected-light imaging, the spatial distribution of signal counts provides contrast related to surface reflectance. Time-correlated single-photon counting (TCSPC) additionally records the delay of each detection relative to an illumination pulse. The resulting arrival-time histogram carries distance information in its timing and reflected-signal strength in its accumulated counts, supporting joint depth and reflectance imaging~\cite{shin2016photon}. The task considered here uses the intensity of the reflected signal across wavelengths to estimate leaf reflectance for disease classification. Under controlled measurement geometry, depth reconstruction is not required.

\noindent\textbf{Leaf Reflectance Measurements and Exposure:}
Plant disease studies use point spectrometers to collect spectra from individual leaf areas and hyperspectral cameras to record spectra across many image locations~\cite{lacotte2022spatial,detring2024quality}. In a common active setup, broadband light illuminates the leaf and spectral optics separate the reflected return into wavelength channels. Integrating detectors accumulate photo-generated charge during an exposure and read it out as an intensity value. The readout circuitry introduces electronic readout noise as it converts the accumulated charge into an output signal. The measurement system uses dark and white reference measurements to convert detector readings into reflectance. Both integrating and photon-counting measurements require controlled geometry and system calibration.

Short exposures allow faster acquisition but limit the number of photons collected in each narrow spectral channel. With weak illumination and short exposures, electronic readout noise can obscure the small reflected-light signal. Stronger illumination supplies more photons within the same exposure, increasing the signal relative to readout noise. Conventional spectrometers and cameras can also measure weak reflected light by extending exposure or combining multiple exposures. A longer exposure increases the accumulated signal relative to readout noise. For a fixed total exposure time, dividing acquisition into more frames introduces more readout noise into the combined measurement~\cite{ma2020quanta}. Photon-counting receivers resolve individual detection events without analog intensity readout and accumulate counts across repeated illumination trials. Sparse returns can contribute to this accumulation while the source remains weak.

\section{Task Definition}
\label{sec:task}

\noindent\textbf{Disease Classifier:}
The disease-classification task distinguishes healthy from infected leaf samples using their reflectance spectra. Linear support vector machines (SVMs) have been used for hyperspectral plant-disease detection~\cite{wei2021identifying,wei2023machine}. A linear SVM trained on full-spectrum reflectances provides a reference for evaluating wavelength selection. Its disease score has the linear form $b+\sum_\lambda w_\lambda\rho_\lambda$, where $\rho_\lambda$ is the reflectance at wavelength $\lambda$, $w_\lambda$ is a learned weight, $b$ is the intercept, and the sum covers all measured wavelengths. Positive scores correspond to an infected decision and negative scores to a healthy decision. Each weight specifies how a change in the corresponding reflectance affects the score. The linear form permits closed-form photon-allocation fractions that minimize the expected disease-score variance under a total photon budget, as derived in Sec.~\ref{sec:transmitter}.

\noindent\textbf{Wavelength Selection:}
Hyperspectral reflectances at neighboring wavelengths are often strongly correlated, so many bands carry overlapping information. Plant-disease studies have shown that a small subset of wavelengths can retain sufficient information for disease classification~\cite{zhu2017hyperspectral,wei2021identifying}. A compact wavelength set also reduces the number of emission wavelengths that the single-photon emitter must support, lowering the hardware requirements for practical deployment.

The successive projections algorithm (SPA), previously used for plant-disease spectral analysis~\cite{zhu2017hyperspectral,zhao2020identification}, generates candidate wavelength subsets with reduced redundancy. Starting from different initial wavelengths, SPA constructs selection sequences by repeatedly choosing the wavelength with the largest remaining variation after projecting out the components represented by previously selected wavelengths. A linear SVM is fitted and evaluated for each candidate subset by cross-validation within the training data. For each subset size, the candidate with the highest mean validation ROC AUC is retained. The one-standard-error rule selects the smallest of these subsets whose mean validation ROC AUC is within one standard error of the highest mean AUC. The standard error is computed from the validation AUCs of the best-performing subset. The retained wavelength set is denoted by $\Lambda^\star$.

After wavelength selection, the linear SVM is retrained using only the retained reflectances~\cite{wei2021identifying,zhu2017hyperspectral}. Retraining fits the weights and intercept jointly to the reduced spectral inputs. The retrained disease score is
\begin{equation}
S=b+\sum_{\lambda\in\Lambda^\star}w_\lambda\rho_\lambda,
\label{eq:capture_classifier}
\end{equation}
where $w_\lambda$ and $b$ denote the retrained weights and intercept, with the decision threshold incorporated into $b$. Both are divided by the Euclidean norm of the fitted weight vector. This positive scaling preserves score signs and rankings and leaves the photon-allocation fractions unchanged. The wavelength set $\Lambda^\star$ specifies which wavelengths the emitter probes, the weights guide photon allocation, and the zero-score boundary $S=0$ provides the reference for receiver-side likelihood evidence (Sec.~\ref{sec:receiver}). The wavelength set and classifier parameters remain fixed during sensing of new samples.

\section{Measurement-Efficient Spectral Acquisition}
\label{sec:method}

\begin{figure*}[t]
\centering
\includegraphics[width=\textwidth]{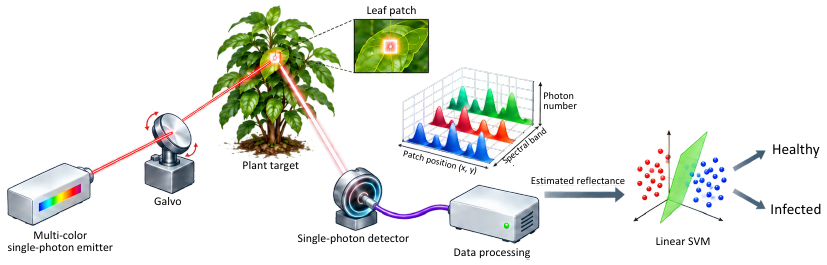}
\caption{\textbf{Conceptual single-photon spectral sensing and disease-decision flow.}
A multi-color single-photon emitter illuminates a leaf patch through a galvo scanner, and the reflected return is recorded by a SPAD. Photon counts accumulated across patches and wavelengths provide reflectance estimates for the frozen linear SVM. Its decision boundary guides the receiver's likelihood-based stopping and disease decision.}
\label{fig:measurement}
\end{figure*}

\subsection{Single-photon Emitter}
\label{sec:transmitter}

The multi-color single-photon emitter in Fig.~\ref{fig:measurement} generates photons at the selected wavelengths $\lambda\in\Lambda^\star$. A galvanometer-driven scanning mirror (galvo) directs these photons toward the leaf. Single-photon emitters include semiconductor quantum dots, neutral atoms, and trapped ions, whose electronic transitions determine their emission wavelengths. Demonstrated implementations include GaAs quantum dots emitting photons near 780~nm with a rate up to 10~MHz~\cite{beguin2018on}, cesium atom--cavity systems emitting photons at 852.4~nm with a 100~kHz rate~\cite{mckeever2004deterministic}, and trapped barium ions emitting photons at 493~nm with a 200~kHz rate~\cite{higginbottom2016pure}. Supporting additional wavelengths can require additional emitters, tuning, or frequency conversion, so fewer wavelengths simplify the quantum sensing hardware. 

The emitter operates at a photon generation rate $f$ across wavelengths and prepares each probe in a single-photon Fock state $\lvert1_\lambda\rangle$ containing exactly one photon. Here, $f$ denotes the number of single-photon probes emitted per second at the emitter output. Each probe occupies a short time window, with successive emissions separated by $1/f$. After interacting with the leaf and traversing the return path, the photon is either detected or lost, giving a Bernoulli detection outcome. The detection probability depends on leaf reflectance, losses along the optical path, and detector efficiency. Independent repetitions at a fixed detection probability produce binomial counts. Classical laser illumination instead has a Poisson-distributed photon number per emission, allowing individual emissions to contain zero, one, or multiple photons. After channel loss, the surviving photon number remains Poisson-distributed.

The emitter interrogates one leaf patch at a time, with the spatial index omitted for clarity. It distributes a total photon budget $B$ across selected wavelengths $\Lambda^\star$ using a fixed allocation fraction $\pi_\lambda^\star$, which is computed before sensing. The emitter transmits $n_\lambda=B\pi_\lambda^\star$ photons at wavelength $\lambda$ toward the patch in batches, with $n_\lambda$ counted at the emitter output. Batching allows the receiver to check whether to stop acquisition (Sec.~\ref{sec:receiver}). The corresponding illumination time is $t_\lambda=n_\lambda/f$. Sequential illumination across wavelengths gives
\begin{equation}
T_{\mathrm{illum}}
=
\sum_{\lambda\in\Lambda^\star}t_\lambda
=
\frac{B}{f}.
\label{eq:illumination_time}
\end{equation}
The rate $f$ can be controlled to allow the single-photon detector to recover from detection dead time between successive photon clicks.

To determine the photon allocation across wavelengths, we quantify how the emitted photon number affects reflectance measurement variance. At a fixed emitted-photon count $n_\lambda$, $\widehat{\rho}_\lambda$ denotes the estimate of the patch's fixed, unknown reflectance $\rho_\lambda$. Each emitted photon produces a signal detection with probability $p_\lambda=s_\lambda\rho_\lambda$, where $s_\lambda$ is the known dimensionless throughput factor at wavelength $\lambda$ that includes optical transmission, geometric collection, and detector efficiency but excludes leaf reflectance. Its physical components are detailed in Sec.~\ref{sec:channel}. The accumulated photon count satisfies $K_\lambda\sim\operatorname{Binomial}(n_\lambda,s_\lambda\rho_\lambda)$. Normalizing this count by the emitted photon number and the known throughput gives the unbiased reflectance estimate $\widehat{\rho}_\lambda=K_\lambda/(n_\lambda s_\lambda)$, with measurement variance
\begin{equation}
\operatorname{Var}\!\left(\widehat{\rho}_\lambda\right)
=
\frac{\rho_\lambda(1-s_\lambda\rho_\lambda)}{n_\lambda s_\lambda}.
\label{eq:allocation_uncertainty}
\end{equation}
The variance describes fluctuations across repeated photon-counting measurements with the patch's true reflectance and the allocation held fixed. Classical laser illumination with the same expected emitted-photon number gives $K_\lambda\sim\operatorname{Poisson}(n_\lambda s_\lambda\rho_\lambda)$ and a reflectance-estimation variance of $\rho_\lambda/(n_\lambda s_\lambda)$. For positive reflectance, the variance ratio is
\begin{equation}
\frac{\operatorname{Var}_{\mathrm{SP}}(\widehat{\rho}_\lambda)}{\operatorname{Var}_{\mathrm{laser}}(\widehat{\rho}_\lambda)}
=1-s_\lambda\rho_\lambda,
\label{eq:source_variance_ratio}
\end{equation}
where the subscripts identify the two sources. At fixed reflectance and throughput, the lower single-photon variance coefficient reduces the emitted photons needed to reach a given reflectance precision. A higher detection probability $s_\lambda\rho_\lambda$ increases this quantum photon-efficiency advantage.

The reflectance measurement variance determines how photon-counting fluctuations affect the disease score. For the estimated score $\widehat{S}=b+\sum_{\lambda\in\Lambda^\star}w_\lambda\widehat{\rho}_\lambda$, independent measurement noise across wavelengths gives
\begin{equation}
\operatorname{Var}(\widehat{S})
=
\sum_{\lambda\in\Lambda^\star}
w_\lambda^2\operatorname{Var}(\widehat{\rho}_\lambda).
\label{eq:score_measurement_variance}
\end{equation}
This variance quantifies photon-counting fluctuations for a patch with fixed reflectance and emitted-photon counts. To obtain a fixed allocation shared across patches, we average this measurement variance over prior reflectance data, with $\mathbb{E}$ denoting the empirical average. The continuous allocation minimizes the expected score variance $\mathbb{E}[\operatorname{Var}(\widehat{S})]$ under the total photon budget:
\begin{equation}
\min_{\{n_\lambda>0\}}\;
\mathbb{E}\!\left[\operatorname{Var}(\widehat{S})\right]
\quad
\mathrm{subject\ to}\quad
\sum_{\lambda\in\Lambda^\star}n_\lambda=B.
\label{eq:photon_allocation_objective}
\end{equation}

For $s_\lambda>0$ and positive coefficients $w_\lambda^2\mathbb{E}[\rho_\lambda(1-s_\lambda\rho_\lambda)]$ at every wavelength, each term in the objective is a positive multiple of $1/n_\lambda$. Its second derivative with respect to $n_\lambda$ is positive for $n_\lambda>0$, making the objective strictly convex.

Introducing a Lagrange multiplier $\nu$ for the total-budget constraint gives
\begin{equation}
\mathcal{L}
=
\mathbb{E}\!\left[\operatorname{Var}(\widehat{S})\right]
+
\nu\left(
\sum_{\lambda\in\Lambda^\star}n_\lambda-B
\right).
\label{eq:allocation_lagrangian}
\end{equation}
Differentiating with respect to $n_\lambda$ gives the stationarity condition
\begin{equation}
\frac{\partial\mathcal{L}}{\partial n_\lambda}
=
-\frac{
w_\lambda^2
\mathbb{E}\!\left[
\rho_\lambda(1-s_\lambda\rho_\lambda)
\right]
}{
s_\lambda n_\lambda^2
}
+\nu
=0.
\label{eq:allocation_stationarity}
\end{equation}
The optimal photon counts are proportional to the square roots of the coefficients multiplying $1/n_\lambda$ in the objective. Applying the budget constraint gives the optimal fraction for the continuous allocation:
\begin{equation}
\pi_\lambda^\star
=
\frac{n_\lambda^\star}{B}
=
\frac{
|w_\lambda|
\sqrt{
\mathbb{E}\!\left[
\rho_\lambda(1-s_\lambda\rho_\lambda)
\right]/s_\lambda
}
}{
\displaystyle
\sum_{\lambda\in\Lambda^\star}
|w_\lambda|
\sqrt{
\mathbb{E}\!\left[
\rho_\lambda(1-s_\lambda\rho_\lambda)
\right]/s_\lambda
}
}.
\label{eq:photon_allocation}
\end{equation}
The square-root form follows variance-minimizing allocation for weighted estimates~\cite{carpentier2015adaptive}. Each wavelength's fraction is proportional to the product of classifier sensitivity $|w_\lambda|$ and the square root of its average reflectance-variance coefficient. The resulting fractions are independent of $B$ and remain fixed during inference.

\subsection{Channel}
\label{sec:channel}

Reflection losses at the galvo and attenuation along the outbound free-space path reduce the fraction of emitted photons reaching the leaf patch (Fig.~\ref{fig:measurement}). At the leaf, photons are reflected, absorbed, or transmitted. A locally planar Lambertian approximation describes reflection at the incident wavelength, with reflected radiance independent of the outgoing direction~\cite{nicodemus1977geometrical}. Within this approximation, the patch reflectance $\rho_\lambda$ specifies the fraction of incident photons reflected into the outward hemisphere. The receiver collects a fraction of the reflected photons through its entrance aperture. The collected fraction depends on aperture size, distance from the patch, and leaf orientation. Return-path propagation and transmission through the receiver's optical components further reduce the number of photons reaching the detector.

The photon-counting analysis excludes ambient light. Spatial and wavelength filtering and time-selective detection can suppress this background~\cite{ren2018wavelength,morris2015imaging}; their implementation is outside the scope of this study. The wavelength-dependent throughput factor $s_\lambda$ combines galvo reflection efficiency, outbound and return-path transmission, geometric collection, receiver optical transmission, and detector efficiency. Because photons are counted at the emitter output, $s_\lambda$ excludes source efficiency. For fixed illumination and collection geometry, calibration against a target with known reflectance and a matched angular reflection profile determines the combined throughput at each wavelength. Using the calibrated throughput compensates for system attenuation in the reflectance estimate, but photon losses still contribute to measurement variance. The throughput remains stable during acquisition from a patch.

\subsection{Receiver}
\label{sec:receiver}
A quantum sensing receiver consists of a front-end single-photon detector and a back-end data processing unit, as shown in Fig.~\ref{fig:measurement}. The receiver synchronizes photon counting with the emitter's timing at rate $f$ and uses the sequential illumination schedule to assign clicks to wavelengths. For each batch, it accumulates detection counts at each wavelength and obtains the corresponding emitted photon numbers from the emitter. 

The receiver checks the accumulated photon counts after each illumination batch and stops acquisition when they provide sufficient evidence for a disease decision. At the $t$th checkpoint, $n_\lambda^{(t)}$ and $K_\lambda^{(t)}$ denote the cumulative emitted photon number and detection count, respectively, at wavelength $\lambda$. For candidate detection probabilities $\mathbf{p}=\{p_\lambda\}_{\lambda\in\Lambda^\star}$, the log-likelihood is, up to terms independent of $\mathbf{p}$,
\begin{equation}
\ell_t(\mathbf{p})
={}
\sum_{\lambda\in\Lambda^\star}
\Big[
K_\lambda^{(t)}\log p_\lambda+
\left(n_\lambda^{(t)}-K_\lambda^{(t)}\right)
\log(1-p_\lambda)
\Big].
\label{eq:sequential_likelihood}
\end{equation}

Substituting $\rho_\lambda=p_\lambda/s_\lambda$ into the classifier expresses the disease score in terms of the detection probabilities:
\begin{equation}
G(\mathbf{p})
=
b+
\sum_{\lambda\in\Lambda^\star}
\frac{w_\lambda}{s_\lambda}p_\lambda
=
S.
\label{eq:probability_score}
\end{equation}
The physically admissible probabilities form $\mathcal{P}=\{\mathbf{p}:0\leq p_\lambda\leq s_\lambda,\ \lambda\in\Lambda^\star\}$. The likelihood comparison uses positive margins $\gamma_+$ and $\gamma_-$ to set the score limits of the infected and healthy hypotheses relative to $S=0$. Classifier scores on labeled prior reflectance data provide $M_+$ and $M_-$: $M_+$ is the median positive score of correctly classified infected samples, and $M_-$ is the median absolute score of correctly classified healthy samples. With the normalized classifier weights, these score magnitudes give distances to $S=0$ in reflectance space. A margin factor $\kappa>0$ sets $\gamma_+=\kappa M_+$ and $\gamma_-=\kappa M_-$ before acquisition. The resulting hypothesis regions are:
\begin{equation}
\begin{aligned}
\mathcal{P}_{+}
&=
\left\{
\mathbf{p}\in\mathcal{P}:
G(\mathbf{p})\geq\gamma_{+}
\right\},
\\
\mathcal{P}_{-}
&=
\left\{
\mathbf{p}\in\mathcal{P}:
G(\mathbf{p})\leq-\gamma_{-}
\right\}.
\end{aligned}
\label{eq:decision_regions}
\end{equation}
The interval $-\gamma_-<S<\gamma_+$ is the indifference region between the two hypotheses. The receiver still classifies samples in this interval.

At checkpoint $t$, the receiver finds the detection probabilities that maximize the log-likelihood under each hypothesis. The difference between the two maxima defines the decision evidence:
\begin{equation}
Z_t
=
\max_{\mathbf{p}\in\mathcal{P}_{+}}\ell_t(\mathbf{p})
-
\max_{\mathbf{p}\in\mathcal{P}_{-}}\ell_t(\mathbf{p}).
\label{eq:sequential_evidence}
\end{equation}
A positive $Z_t$ favors the infected hypothesis, while a negative $Z_t$ favors the healthy hypothesis. The magnitude $|Z_t|$ measures the log-likelihood advantage of the favored hypothesis. This sequential generalized likelihood-ratio comparison evaluates composite hypotheses defined by the classifier boundary and margins~\cite{lai1988near}.

A stopping threshold $h>0$ is fixed before sensing and controls how much evidence is required for early stopping. At each checkpoint, acquisition stops with an infected decision if $Z_t\geq h$ and with a healthy decision if $Z_t\leq-h$. When $|Z_t|<h$ and the cumulative emitted photon number is below the acquisition budget $B_{\max}$, illumination continues with another batch. If $B_{\max}$ is reached without a threshold crossing, the receiver computes reflectance estimates from the final counts and determines the decision from the sign of the fixed classifier's disease score.

The log-likelihood is strictly concave at interior probabilities when $n_\lambda^{(t)}>0$ at every wavelength, since
\begin{equation}
\frac{\partial^2\ell_t}{\partial p_\lambda^2}
=
-\frac{K_\lambda^{(t)}}{p_\lambda^2}
-
\frac{n_\lambda^{(t)}-K_\lambda^{(t)}}{(1-p_\lambda)^2}
<0.
\label{eq:likelihood_curvature}
\end{equation}
The physical bounds and linear score constraints define convex feasible regions. The boundaries $\gamma_+$ and $-\gamma_-$ lie strictly inside the attainable score range, so both regions contain feasible interior points. Under the physical bounds alone, the likelihood is maximized at $p_\lambda=\min\{K_\lambda^{(t)}/n_\lambda^{(t)},s_\lambda\}$. If this solution satisfies the score constraint of the region being tested, it also maximizes the likelihood within that region. Otherwise, the score constraint is active at the maximum. Introducing nonnegative Lagrange multipliers $\nu_+$ and $\nu_-$ for the infected and healthy constraints gives
\begin{equation}
\begin{aligned}
\mathcal{L}_{+}
&=
\ell_t(\mathbf{p})
+
\nu_{+}\left[G(\mathbf{p})-\gamma_{+}\right],
\\
\mathcal{L}_{-}
&=
\ell_t(\mathbf{p})
+
\nu_{-}\left[-G(\mathbf{p})-\gamma_{-}\right].
\end{aligned}
\label{eq:receiver_lagrangian}
\end{equation}

For a fixed multiplier, maximizing either Lagrangian over $\mathcal{P}$ separates into independent subproblems, one per wavelength. An interior solution satisfies
\begin{equation}
\frac{K_\lambda^{(t)}}{p_\lambda}
-
\frac{n_\lambda^{(t)}-K_\lambda^{(t)}}{1-p_\lambda}
\pm
\nu_{\pm}\frac{w_\lambda}{s_\lambda}
=
0,
\label{eq:receiver_stationarity}
\end{equation}
where the upper and lower signs correspond to the infected and healthy regions, respectively. Multiplying this equation by $p_\lambda(1-p_\lambda)$ gives a quadratic equation for each probability. The interior stationary point and admissible endpoints determine the maximum of each wavelength's subproblem. The resulting score $G(\mathbf{p})$ is nondecreasing in $\nu_+$ and nonincreasing in $\nu_-$. A one-dimensional search first brackets the required multiplier and then uses bisection to satisfy $G(\mathbf{p})=\gamma_+$ for the infected hypothesis or $G(\mathbf{p})=-\gamma_-$ for the healthy hypothesis.

Algorithm~\ref{alg:classifier_acquisition} summarizes CLASSES for a capture containing $R$ leaf patches, indexed by $r$, under a total emitted-photon budget $B_{\max}$. The capture score is the mean of the $R$ patch scores, while the stopping test uses the sum of the patch log-likelihoods. Before integer rounding, the capture budget assigns a fraction $\pi_\lambda^\star/R$ to each patch--wavelength pair. 

Each evidence check updates $R|\Lambda^\star|$ detection probabilities. Let $I$ denote the maximum number of bracketing and bisection iterations per constrained likelihood fit, and let $Q$ be the number of checkpoints reached before acquisition ends. At most two fits are needed per check, giving $\mathcal{O}(QIR|\Lambda^\star|)$ processing per capture. The likelihood solver uses $\mathcal{O}(R|\Lambda^\star|)$ working memory and operates on cumulative photon counts.

\begin{algorithm}[t]
\algrenewcommand\algorithmicrequire{\textbf{Input:}}
\algrenewcommand\algorithmicensure{\textbf{Output:}}
\caption{CLASSES for single-photon capture acquisition}
\label{alg:classifier_acquisition}
\small
\begin{algorithmic}[1]
\Require $R$, $\Lambda^\star$, classifier $(w,b)$, throughput factors $\{s_\lambda\}$, and prior reflectance information
\Require Prior-derived $M_+,M_-$, margin factor $\kappa$, threshold $h$, capture budget $B_{\max}$, and fixed batch checkpoints
\Ensure Disease decision and final reflectance estimates $\{\widehat\rho_{r,\lambda}\}$
\Statex \textbf{Offline configuration}
\State Compute $\{\pi_\lambda^\star\}$ using Eq.~\eqref{eq:photon_allocation}
\State $\gamma_+\gets\kappa M_+$, $\gamma_-\gets\kappa M_-$
\State Construct integer batches using the fixed checkpoints and fractions $\pi_\lambda^\star/R$, with at least one photon per patch--wavelength pair in the first batch and cumulative emissions ending at $B_{\max}$
\State $\mathcal P\gets\{\mathbf p:0\leq p_{r,\lambda}\leq s_\lambda\text{ for all }(r,\lambda)\}$
\State $G(\mathbf p)\gets b+\frac{1}{R}\sum_{r=1}^{R}\sum_{\lambda\in\Lambda^\star}\frac{w_\lambda}{s_\lambda}p_{r,\lambda}$
\State Define $\mathcal P_+$ and $\mathcal P_-$ using Eq.~\eqref{eq:decision_regions} with this $G$
\Statex \textbf{Online capture acquisition}
\State Initialize $t\gets0$, $B\gets0$, $\mathit{decision}\gets\mathrm{undecided}$, and all emitted and detected counts to zero
\While{$B<B_{\max}$ \textbf{and} $\mathit{decision}=\mathrm{undecided}$}
    \State $t\gets t+1$
    \State Emit the next scheduled batch across all patch--wavelength pairs and update cumulative counts $n_{r,\lambda}^{(t)}$, $K_{r,\lambda}^{(t)}$
    \State $B\gets\sum_{r=1}^{R}\sum_{\lambda\in\Lambda^\star}n_{r,\lambda}^{(t)}$
    \State Form the joint $\ell_t(\mathbf p)$ by summing Eq.~\eqref{eq:sequential_likelihood} over all patches
    \State Compute $Z_t$ using Eq.~\eqref{eq:sequential_evidence}
    \If{$Z_t\geq h$}
        \State $\mathit{decision}\gets\mathrm{infected}$
    \ElsIf{$Z_t\leq-h$}
        \State $\mathit{decision}\gets\mathrm{healthy}$
    \EndIf
\EndWhile
\State $\widehat\rho_{r,\lambda}\gets K_{r,\lambda}^{(t)}/(n_{r,\lambda}^{(t)}s_\lambda)$ for all $(r,\lambda)$
\State $\widehat S\gets b+\frac{1}{R}\sum_{r=1}^{R}\sum_{\lambda\in\Lambda^\star}w_\lambda\widehat\rho_{r,\lambda}$
\If{$\mathit{decision}=\mathrm{undecided}$}
    \If{$\widehat S>0$}
        \State $\mathit{decision}\gets\mathrm{infected}$
    \Else
        \State $\mathit{decision}\gets\mathrm{healthy}$
    \EndIf
\EndIf
\State \Return $\mathit{decision}$, $\{\widehat\rho_{r,\lambda}\}$
\end{algorithmic}
\end{algorithm}

\section{Experimental Setup}
\label{sec:experimental_setup}

\begin{figure}[t]
\centering
\includegraphics[width=\columnwidth]{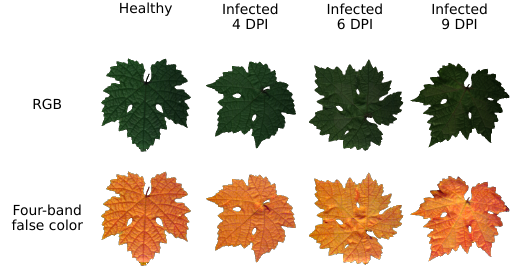}
\caption{RGB previews and four-band false-color visualizations of grapevine captures.}
\label{fig:dataset_examples}
\end{figure}

\noindent\textbf{Dataset and Preprocessing:}
We use a publicly available hyperspectral dataset of grapevine leaves affected by downy mildew~\cite{lacotte2022spatial}. The evaluation dataset contains 150 captures from 34 physical leaves: 19 healthy captures from 5 leaves and 131 infected captures from 29 leaves. Each capture is a hyperspectral image of one leaf, with 224 spectral bands spanning approximately 398--1004~nm. Dark and white reference measurements calibrate each hyperspectral cube to reflectance. A normalized difference vegetation index (NDVI) mask isolates the leaf pixels, which are divided into 16 spatial patches with approximately equal pixel counts. The patch count is a fixed acquisition design choice. Each patch's mean spectrum inherits its physical leaf's disease label and provides the reference reflectance for the photon-counting simulations. Infected training captures cover 4--9 days post inoculation (DPI), while infected test captures cover 2--9 DPI from held-out physical leaves. The experiments exclude 1 DPI because the frozen classifiers provide poor disease discrimination on its reference reflectances.

Fig.~\ref{fig:dataset_examples} shows RGB previews and four-band false-color visualizations of healthy and infected captures. For the false-color display, the mean reflectance at 863.92 and 972.84~nm is assigned to red, 707.25~nm to green, and 400.28~nm to blue, using a common display mapping across captures.

\noindent\textbf{Data Splits and Classifier Training:}
We divide physical leaves into five groups and use each group once for testing, with the other four used for training. All captures of a leaf stay in the same group. Within the training data, three-fold validation on separate leaves evaluates candidate wavelength sets. Three-fold stratified cross-validation over training patch spectra selects the SVM regularization parameter. Validation predictions from the training data determine the final healthy--infected decision threshold, which is incorporated into the classifier intercept $b$, and provide the score distances $M_+$ and $M_-$ used to set the early-stopping margins. The training reflectances provide the photon-allocation prior, with equal weight for the healthy and infected classes. The selected wavelengths, classifier parameters, margins, and allocation fractions remain fixed during testing.

\noindent\textbf{Single-Photon Quantum Sensing Configuration:}
The simulations use a throughput factor $s$ shared across wavelengths, with $s=0.5$ unless otherwise stated. Both sources use the same reference reflectances, wavelength sets, classifiers, and throughput settings. CLASSES uses variance coefficients and count likelihoods corresponding to each source's photon statistics. Fixed-budget reflectance comparisons match the emitter-output photon budget: an exact count for the single-photon emitter and an expected count for classical laser illumination. Each capture contains 16 patches and has one total photon budget and one capture-level disease decision. Algorithm~\ref{alg:classifier_acquisition} gives the capture-level implementation of CLASSES.

We use uniform photon allocation across the selected wavelengths with fixed-budget acquisition as the \emph{baseline}: it collects each capture's full assigned budget without early stopping. Acquisition-policy comparisons use the same source, wavelength set, classifier, throughput, and test captures for the baseline and CLASSES.

\noindent\textbf{Simulation Settings:}
The reflectance experiments use 1,000 Monte Carlo repetitions per setting, with measurement errors checked against analytical predictions. Final disease-detection evaluations use 200 repetitions per capture. We use $\kappa=0.3$, a checkpoint limit of 256 and a stopping threshold of $h=6$ unless otherwise stated. Sec.~\ref{sec:receiver_runtime} examines how checkpoint scheduling affects photon cost and runtime, and Sec.~\ref{sec:parameter_selection} evaluates the stopping threshold and wavelength selection.

For retrospective acquisition-policy comparisons, a reference AUC specifies the performance sought under fixed-budget acquisition. Linear interpolation in log photon budget selects budget caps from adjacent sampled points at the first target crossing. Independent Monte Carlo runs at the integer-rounded caps then measure achieved AUC, BAcc, and mean photon cost under fixed-budget acquisition or early stopping. Source comparisons also use independent simulations at selected budgets; their quantitative photon savings use the simulated mean photon costs and achieved performance.

\noindent\textbf{Evaluation Metrics:}
Reflectance error is measured by root mean squared error (RMSE) against the fixed reference reflectances, pooling squared errors equally across captures, patches, and selected wavelengths. The area under the receiver operating characteristic curve (AUC) measures how reliably continuous capture-level classifier scores rank infected captures above healthy captures and is computed separately for each Monte Carlo repetition within each held-out fold. Balanced accuracy (BAcc) is the mean of the healthy- and infected-class recalls from the receiver's final decisions. Photon cost is the mean emitted photon number per capture, summed over all patches and selected wavelengths until acquisition ends. Photon savings are relative reductions in mean cost against the stated reference configuration. Within each fold, BAcc and mean photon cost give equal weight to the two classes and to physical leaves within each class, with captures averaged within each leaf. Task results are averaged over Monte Carlo repetitions and then equally across the five outer folds.

\section{Evaluation}
\label{sec:eval}

\subsection{Single-Photon vs. Classical Laser}
\label{sec:single_photon_performance}

\begin{figure*}[t]
\centering
\includegraphics[width=\textwidth]{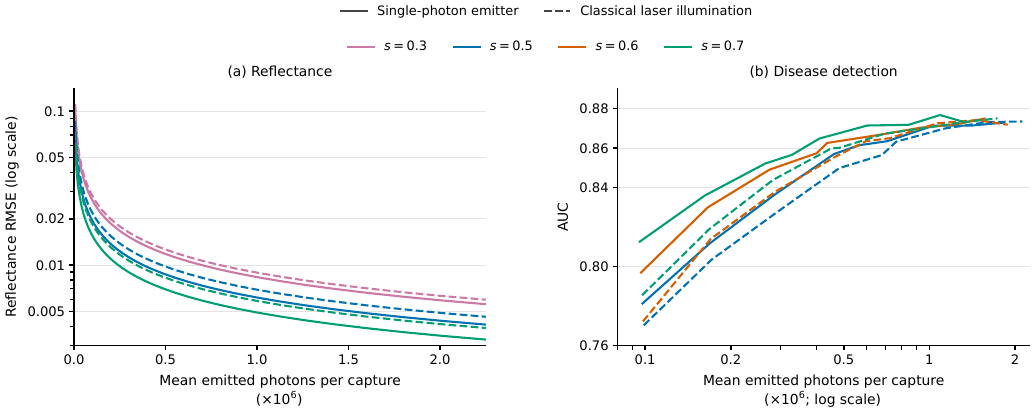}
\caption{Comparison of single-photon and classical laser illumination. (a) Analytical reflectance RMSE under the baseline acquisition policy, for $s=0.3,0.5,0.7$. (b) Monte Carlo AUC under CLASSES, for $s=0.5,0.6,0.7$.}
\label{fig:single_photon_comparison}
\end{figure*}

Fig.~\ref{fig:single_photon_comparison}(a) compares leaf-reflectance estimation under the baseline acquisition policy, using the four wavelengths selected in the first fold. The analytical curves show the quantum precision advantage predicted by Eq.~\eqref{eq:source_variance_ratio}: the single-photon emitter gives lower RMSE at matched mean emitted-photon budgets. For both sources, RMSE decreases with the inverse square root of the photon budget, while the lower single-photon variance coefficient reduces the photons needed to reach a given error. Simulations at budgets selected for an RMSE of $0.01$ confirm photon savings of 12.6\% at $s=0.3$, 20.9\% at $s=0.5$, and 29.3\% at $s=0.7$.

Fig.~\ref{fig:single_photon_comparison}(b) shows that the quantum precision advantage persists in disease discrimination under CLASSES. At limited photon budgets, single-photon illumination achieves higher AUC for similar mean emitted-photon costs. At budgets selected using a reference AUC of $0.86$, the single-photon emitter uses 16.9\% fewer photons than classical laser illumination at $s=0.5$, 33.0\% fewer at $s=0.6$, and 31.9\% fewer at $s=0.7$. Absolute differences in both AUC and BAcc remain below one percentage point in each comparison. 

The factor $1-s\rho_\lambda$ explains the throughput trend in Fig.~\ref{fig:single_photon_comparison}(a): photon loss weakens the quantum precision advantage at low detection probabilities. Under the continuous allocation in Eq.~\eqref{eq:photon_allocation}, the smaller single-photon variance coefficients also give a lower minimum expected disease-score variance at the same photon budget. Task-level savings additionally depend on how counting noise affects classifier-score rankings and the likelihood evidence used for early stopping, so they need not scale proportionally with the reflectance-variance reduction. Under the adopted stopping policy, the AUC curves flatten around $0.87$--$0.88$ at larger budgets. Further precision gains provide little AUC improvement when score rankings remain unchanged, while captures with sufficient evidence stop before reaching the cap. For the reference-AUC comparison, increasing $s$ from $0.6$ to $0.7$ reduces mean photon cost by approximately 18\% for the single-photon emitter and 19\% for the laser, leaving the single-photon saving relative to the laser close to one third.

\subsection{Photon Allocation and Early Stopping}
\label{sec:acquisition_performance}

\begin{figure}[t]
\centering
\includegraphics[width=\columnwidth]{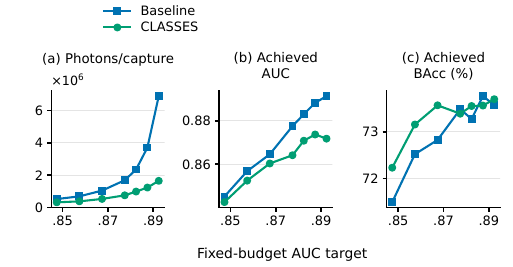}
\caption{Photon cost and achieved classification performance of CLASSES and the baseline across fixed-budget AUC targets. (a) Mean emitted photons per capture. (b) Achieved AUC. (c) Achieved BAcc.}
\label{fig:allocation_stopping}
\end{figure}

\begin{figure}[t]
\centering
\includegraphics[width=\columnwidth]{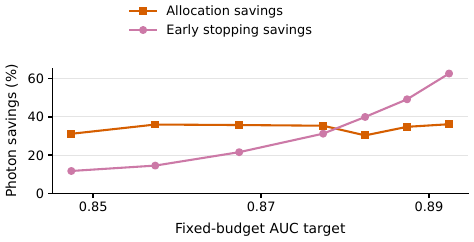}
\caption{Photon savings from the two components of CLASSES. Allocation savings are relative to the baseline; early stopping savings are relative to CLASSES without early stopping.}
\label{fig:allocation_stopping_savings}
\end{figure}

Fig.~\ref{fig:allocation_stopping} compares CLASSES with the baseline using the single-photon emitter. The horizontal axis specifies seven fixed-budget AUC targets from $0.8474$ to $0.8924$, with the upper end close to the frozen classifier's mean AUC of $0.8974$ on reference reflectances. For each target, the two allocations select separate budgets retrospectively from their held-out fixed-budget curves; early stopping retains the classifier-informed cap. Panels (b) and (c) report the achieved performance after acquisition.

CLASSES uses fewer photons at every target, with savings of 39.3--76.1\% in Fig.~\ref{fig:allocation_stopping}(a). Its photon cost grows more slowly than the baseline's as the target increases. The achieved AUC levels off near $0.87$ in panel (b), while absolute BAcc differences remain below one percentage point throughout panel (c). At the target of $0.8674$, CLASSES saves 49.6\% of the photons, with an AUC decrease of 0.43 percentage points and a BAcc increase of 0.74 percentage points. This is the largest displayed saving with both absolute metric differences below one percentage point. At the highest target, the saving reaches 76.1\%, with an AUC decrease of 1.96 percentage points and a BAcc increase of 0.12 percentage points. The larger AUC gaps at higher targets, despite small BAcc differences, indicate a stronger effect on score rankings than on aggregate class-balanced recall.

Fig.~\ref{fig:allocation_stopping_savings} separates the successive reductions from the allocation and early-stopping components of CLASSES. Allocation alone reduces fixed-budget photon cost by 30.3--36.2\%, with observed AUC differences between the two fixed-budget configurations below 0.5 percentage points across all targets. The allocation fractions remain fixed as the budget changes, but the photon cost needed at a target AUC also depends on how counting noise changes capture-score rankings. Early stopping savings increase from 11.8\% to 62.6\% of the classifier-informed fixed budget as the target rises, while the stopping threshold remains fixed. Larger fixed budgets leave more illumination to avoid once the counts support a decision. These reductions apply successively: at the highest target, allocation saves 36.2\% of the baseline budget, and early stopping removes 62.6\% of the remaining budget, yielding the combined saving of 76.1\%.

\subsection{Ablation Study}
\label{sec:acquisition_ablation}

\begin{table}[t]
\centering
\caption{Ablation of CLASSES. The first and last rows are the baseline and CLASSES, respectively. Percentages indicate photon savings relative to the baseline.}
\label{tab:acquisition_ablation}
\small
\setlength{\tabcolsep}{2pt}
\begin{tabular}{ccrcc}
\toprule
\shortstack{Classifier-informed\\allocation} &
\shortstack{Early\\stopping} &
\shortstack{Mean emitted\\photons ($\times10^6$)} & AUC & BAcc \\
\midrule
No  & No  & 3.711 (0.00\%)  & 0.8882 & 73.76\% \\
Yes & No  & 2.420 (34.81\%) & 0.8865 & 73.58\% \\
No  & Yes & 1.837 (50.50\%) & 0.8693 & 73.54\% \\
Yes & Yes & 1.230 (66.86\%) & 0.8736 & 73.56\% \\
\bottomrule
\end{tabular}
\end{table}

Table~\ref{tab:acquisition_ablation} separates the contributions of photon allocation and early stopping at a fixed-budget reference AUC of $0.8874$. Each allocation selects its own fixed budget following Sec.~\ref{sec:acquisition_performance}. Each stopped configuration retains the cap of its corresponding fixed-budget configuration.

Allocation alone saves 34.81\% of the photons, with AUC and BAcc decreases of 0.17 and 0.18 percentage points. Adding early stopping to the baseline saves 50.50\%, accompanied by AUC and BAcc decreases of 1.89 and 0.22 percentage points. With classifier-informed allocation, early stopping saves a further 49.17\% relative to allocation alone, with AUC and BAcc decreases of 1.29 and 0.02 percentage points. Early stopping removes a similar proportion of each fixed budget, but the classifier-informed configuration incurs smaller performance losses.

Classifier-informed allocation operates from the first illumination batch, so captures that stop early have already been probed according to classifier sensitivity and measurement uncertainty. Compared with uniform allocation and early stopping, CLASSES uses 33.05\% fewer photons and achieves an AUC higher by 0.43 percentage points, with nearly unchanged BAcc. Relative to the baseline, the combined saving is 66.86\%, with AUC and BAcc decreases of 1.46 and 0.20 percentage points at this setting.

\begin{figure}[t]
\centering
\includegraphics[width=\columnwidth]{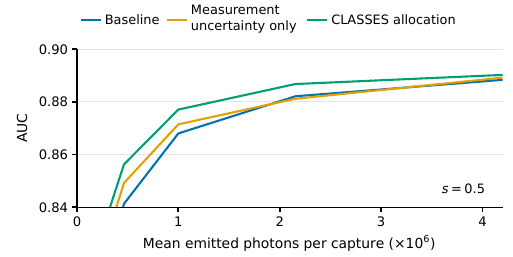}
\caption{Effect of classifier weights on the allocation component of CLASSES under fixed-budget acquisition.}
\label{fig:classifier_weight_ablation}
\end{figure}

Fig.~\ref{fig:classifier_weight_ablation} isolates the contribution of classifier weights by comparing three allocation rules under fixed-budget acquisition without early stopping. All three retain the same wavelength set and classifier. The measurement-uncertainty-only rule omits $|w_\lambda|$ from Eq.~\eqref{eq:photon_allocation} and normalizes the remaining terms, using the same prior reflectance data. It assigns more photons to wavelengths with larger expected reflectance-estimation variance at equal photon counts. The uncertainty-only and baseline curves cross, while CLASSES allocation gives higher AUC over the displayed budget range.

Each wavelength's measurement variance contributes to disease-score variance with a factor of $w_\lambda^2$ in Eq.~\eqref{eq:score_measurement_variance}. A wavelength with high reflectance uncertainty can have little influence on the disease score when its $|w_\lambda|$ is small. Including $|w_\lambda|$ combines measurement uncertainty with classifier sensitivity and gives the continuous allocation that minimizes the expected score variance under the photon budget. At larger budgets, counting noise decreases under all three allocations and the AUC gaps narrow, reducing the benefit of directing photons according to classifier sensitivity.

\subsection{Runtime}
\label{sec:receiver_runtime}

\begin{figure}[t]
\centering
\includegraphics[width=\columnwidth]{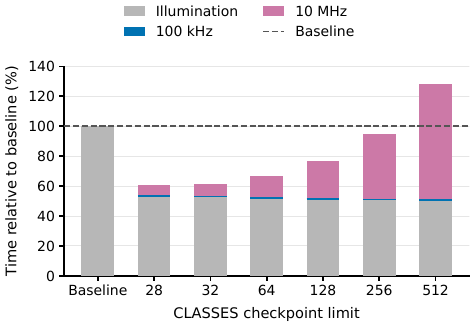}
\caption{Estimated illumination-plus-processing time of CLASSES at two reference output rates, normalized by the baseline time at the corresponding rate. Blue and pink upper edges show total time at 100~kHz and 10~MHz, respectively, with the 100~kHz bars overlaid. Gray shows the illumination contribution. The dashed line marks 100\% of the baseline time.}
\label{fig:checkpoint_runtime}
\end{figure}

We evaluate the online runtime of CLASSES and its effect on acquisition-time savings using the single-photon emitter. The baseline and CLASSES retain their respective budgets from the $0.8674$ reference-AUC setting in Sec.~\ref{sec:acquisition_performance}. We sweep checkpoint limits of 28, 32, 64, 128, 256, and 512. When a schedule cannot check every illumination batch, it places checks more densely near the start of acquisition. A separate Monte Carlo run uses 200 repetitions for each of the 150 test captures. Within each repetition, the six stopping schedules use the same simulated count sequence. Each online execution is timed once.

The NumPy/Numba implementation runs on a single CPU thread; platform details are given in Appendix~\ref{sec:runtime_details}. Online processing time includes count accumulation and final reflectance and score computation for both strategies; CLASSES additionally evaluates the stopping evidence. Timing excludes photon-count generation, data loading, compilation, and warmup. We estimate serial acquisition time by adding measured online processing to $B/f$ in Eq.~\eqref{eq:illumination_time}, with illumination paused during processing. The conversion uses reference output rates of 100~kHz and 10~MHz, each held constant across the selected wavelengths. Wavelength switching, spatial scanning, and detector-data transfer are excluded. We average repetitions within each capture and captures within each leaf, then give equal weight to leaves within each class, to the two classes, and to the five folds.

Fig.~\ref{fig:checkpoint_runtime} expresses time relative to the baseline at each rate. Table~\ref{tab:runtime_photon_cost} reports the corresponding photon costs and processing times. Increasing the checkpoint limit from 28 to 512 raises photon savings from 46.7\% to 49.7\%, calculated from the reduction in mean emitted photons relative to the baseline. Mean online processing grows from 7.63 to 81.45~ms, and the mean number of evidence checks rises from 23.9 to 238.2 per capture. Across the six schedules, observed AUC reductions relative to the baseline range from 0.67 to 0.93 percentage points, and BAcc reductions remain below 0.05 percentage points.

The 10~MHz scenario uses the repetition-rate scale demonstrated for spin-flip Raman photon generation in a GaAs quantum dot~\cite{beguin2018on}. At this reference output rate, the baseline requires an estimated 104.25~ms per capture. A checkpoint limit of 28 reduces this to 63.20~ms, a 39.4\% saving. At the limit of 256 used in the other experiments, 52.78~ms of illumination and 45.83~ms of processing give a total of 98.62~ms, a 5.4\% saving. Increasing the limit to 512 avoids only 0.31~ms of illumination while adding 35.62~ms of processing. The total reaches 133.92~ms, exceeding the baseline by 28.5\%.

The 100~kHz scenario uses the repetition-rate scale demonstrated for a single optically trapped cesium atom coupled to a high-finesse cavity~\cite{mckeever2004deterministic}. At this reference output rate, longer illumination makes processing a smaller fraction of acquisition time. With a limit of 256, estimated acquisition time falls from 10.424 to 5.324~s, a 48.9\% reduction. Both rates use the same photon-count outcomes and measured processing times; the difference comes from the illumination time saved per photon.

\subsection{Photon Efficiency across Infection Stages}
\label{sec:dpi_performance}

\begin{figure}[t]
\centering
\includegraphics[width=\columnwidth]{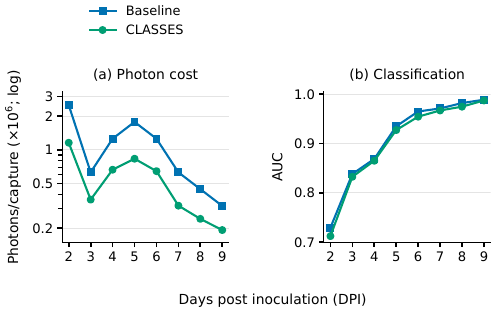}
\caption{Photon cost and disease discrimination of CLASSES and the baseline across infection stages. Budgets use stage-specific reference AUCs. (a) Mean emitted photons per capture (logarithmic scale). (b) Achieved AUC.}
\label{fig:dpi_performance}
\end{figure}

Infection stage changes the spectral evidence available to the classifier. We compare CLASSES with the baseline separately at 2--9 DPI to assess photon savings and classification performance as disease-related spectral differences develop. Each stage uses the same held-out healthy captures within each fold. A common rule selects each stage's reference AUC from its baseline curve over the nominal-budget range of $10^4$--$10^9$ photons per capture. We normalize AUC and the logarithm of actual mean photon cost to their endpoint ranges and select the sampled point farthest above the line joining the endpoints. Its AUC defines the stage's reference AUC, and its budget is used by the baseline. CLASSES selects its budget from the fixed-budget curve of its allocation component for the same reference AUC, following Sec.~\ref{sec:acquisition_performance}, and applies early stopping within that budget.

Fig.~\ref{fig:dpi_performance}(a) shows the highest photon cost at 2 DPI and a second, smaller peak at 5 DPI, followed by decreasing costs through 9 DPI. CLASSES reduces mean emitted-photon cost by 39.1--53.9\% across the evaluated stages. In Fig.~\ref{fig:dpi_performance}(b), both strategies achieve higher AUC in the later stages, approaching $0.99$ at 9 DPI. Relative to the baseline, AUC decreases by 1.70 percentage points at 2 DPI and 1.05 percentage points at 6 DPI; the decrease remains below 0.78 percentage points at all other stages. Absolute changes in BAcc remain below 0.5 percentage points at every stage. At 2 DPI, the AUC decrease with nearly unchanged BAcc shows a loss in score ranking without a comparable change in class-balanced recall.

At these stage-specific operating points, the baseline uses about 7.9 times as many photons at 2 DPI as at 9 DPI, yet achieves substantially lower AUC. The earlier-stage reference spectra provide less separation between healthy and infected classifier scores; additional photons reduce counting noise around those spectra. CLASSES avoids $1.35\times10^6$ photons per capture at 2 DPI, compared with $0.12\times10^6$ at 9 DPI, giving a larger absolute reduction in the more photon-demanding measurement. From 5 to 9 DPI, the baseline photon cost falls by 82.2\% while the reference AUC rises from $0.935$ to $0.991$. The savings at 2--3 DPI extend the acquisition benefit to infection stages outside the classifier's 4--9 DPI training window.

\subsection{Parameter Selection}
\label{sec:parameter_selection}
\label{sec:wavelength_selection}

\noindent\textbf{Stopping Threshold:}

\begin{figure}[t]
\centering
\includegraphics[width=\columnwidth]{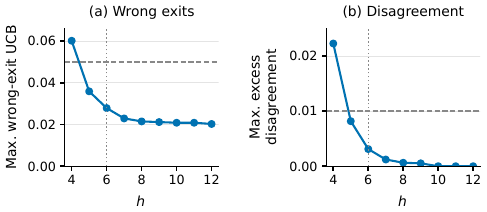}
\caption{Stopping-threshold analysis for CLASSES. (a) Maximum wrong-exit upper confidence bound (UCB). (b) Maximum excess disagreement. Dashed lines mark tolerances of 0.05 and 0.01, and dotted lines mark $h=6$.}
\label{fig:parameter_selection}
\end{figure}

We evaluate the stopping threshold $h$ of CLASSES on each fold's training captures with the checkpoint limit fixed at 256. Each fold uses a budget cap obtained from its fixed-budget training AUC curve at a reference AUC of $0.94$, held fixed across thresholds. Two independently seeded runs each use 80 photon-counting repetitions per capture, sharing count trajectories across thresholds within each run. A third independently seeded run checks $h=6$. Mean AUC losses are averaged equally across folds and the two analysis runs.

Prior early-exit studies assess consistency with a full model and the additional loss introduced by early exiting~\cite{schuster2022confident,jazbec2024fast}. We compare the receiver's decisions with the frozen classifier's decisions on reference reflectances. Both reliability measures exclude captures inside the indifference region. A wrong exit is a threshold crossing toward the opposite reference decision. For each eligible leaf, we compute a one-sided 95\% Clopper--Pearson upper confidence bound (UCB) from its wrong-exit count and total simulated trials for eligible captures, including trials without a threshold crossing~\cite{clopper1934use}. We average these bounds equally over eligible leaves within each class and then equally across classes. Excess disagreement is the stopped strategy's disagreement rate with the reference decision minus that of paired fixed-budget acquisition with the same classifier-informed allocation, using the same weighting. Panels (a--b) report the maximum of each metric across the two analysis runs and five folds. We use tolerances of $0.05$ for the wrong-exit UCB and $0.01$ for excess disagreement.

Fig.~\ref{fig:parameter_selection}(a--b) compares integer stopping thresholds. Both $h=5$ and $h=6$ satisfy the tolerances. Increasing the threshold from $h=5$ to $h=6$ reduces the maximum wrong-exit UCB from $0.0359$ to $0.0279$ and maximum excess disagreement from $0.0082$ to $0.0031$. The mean AUC loss relative to paired fixed-budget acquisition also falls from 1.35 to 0.58 percentage points. Both reliability curves begin to flatten around $h=6$, which leaves a larger margin below the tolerances. The adopted threshold also satisfies both tolerances in the independent run. With $h=6$ fixed, the tested CLASSES configurations in the reference-AUC and throughput sweeps also meet both tolerances (Table~\ref{tab:h_validation}).

\begin{figure}[t]
\centering
\includegraphics[width=\columnwidth]{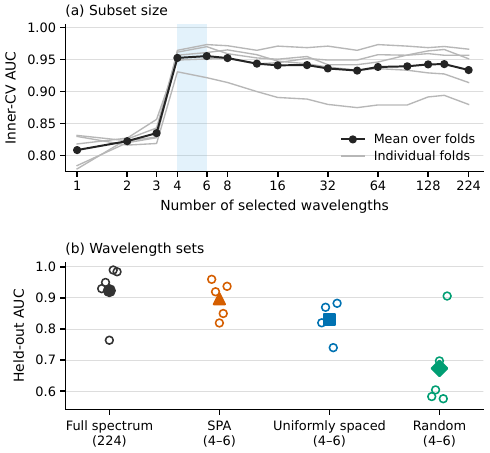}
\caption{Wavelength selection on reference reflectances. (a) Inner-validation AUC versus subset size. (b) Held-out AUC for different wavelength sets; hollow markers show fold results and solid markers show their means.}
\label{fig:band_selection}
\end{figure}

\noindent\textbf{Wavelength Selection:}
We compare wavelength sets using reference reflectances, fitting a separate linear SVM for each set. Fig.~\ref{fig:band_selection}(a) shows the best inner-validation AUC at each subset size within each training split. The mean across the five folds rises sharply from three to four wavelengths and peaks at six. The one-standard-error rule selects four wavelengths in four folds and six wavelengths in the remaining fold. Table~\ref{tab:selected_wavelengths} lists the retained wavelengths in each fold. Fig.~\ref{fig:band_selection}(b) compares the retained wavelengths with the full spectrum and equal-sized uniformly spaced or randomly selected subsets on the held-out test captures. Each random-selection fold value averages the AUCs of 20 independently selected subsets.

The selected wavelengths achieve a mean held-out AUC of $0.8974$, compared with $0.8292$ for uniformly spaced subsets and $0.6731$ for random subsets. The differences between equal-sized subsets show that classification depends on which wavelengths are retained, in addition to their number. The full-spectrum classifier achieves a mean AUC of $0.9237$ using all 224 bands. The selected sets require the emitter to support four to six wavelengths, at an observed cost of 2.63 percentage points in mean held-out AUC relative to the full spectrum.

\section{Related Work}
\label{sec:related}

\noindent\textbf{Spectral Sensing for Plant Disease Detection:}
Hyperspectral plant-disease studies use measured spectra to identify disease-sensitive features and train classification models~\cite{rumpf2010early,lacotte2022spatial,mahlein2018hyperspectral}. Wavelength-selection studies identify compact spectral subsets using statistical or classification criteria, including subsets that guide the design of dedicated multispectral sensors and spectral filters~\cite{fernandez2021cucumber,al2019assessment,wei2021identifying}. Vatter et al. also compare high- and lower-cost optical instruments for pre-symptomatic disease detection~\cite{vatter2024comparing}. These studies adapt the spectral configuration and instrument choice to the disease task. CLASSES additionally controls the number of emitted photons assigned to each selected wavelength and uses accumulated counts to decide when acquisition ends.

\noindent\textbf{Photon-Efficient Quantum Sensing:}
Nonclassical probes can improve the precision of optical loss measurements. Whittaker et al. demonstrate sub-shot-noise absorption spectroscopy with heralded single photons~\cite{whittaker2017absorption}. Sabines-Chesterking et al. use active feed-forward to improve transmission-measurement precision per input probe photon~\cite{sabines2017sub}. Matsuzaki and Tahara extend sub-shot-noise absorption spectroscopy to broadband measurements and use the resulting spectra to improve neural-network estimates of mixture concentrations~\cite{matsuzaki2022superresolution}. In our pipeline, the single-photon source reduces emitted-photon requirements relative to classical laser illumination at comparable disease discrimination.

\noindent\textbf{Adaptive and Task-Guided Photon Acquisition:}
Photon-counting measurements support spectral classification of sparse depth data, hyperspectral LiDAR perception, and active vegetation imaging~\cite{altmann2018spectral,taher2022feasibility,wang2026active}. Adaptive acquisition methods update spatial sampling locations and acquisition times from intermediate scene estimates~\cite{halimi2019fast}. FoveaSPAD uses depth priors to concentrate histogram resources~\cite{folden2024foveaspad}, while Koerner et al. inhibit selected SPAD detections to reduce detection energy in passive imaging~\cite{koerner2024photon}. Guo et al. use photon arrival times and adaptive optical displacement to retrieve information from reflective intelligent surfaces~\cite{guo2026quantum}. For Bernoulli observations, Medin et al. optimize sampling and stopping to reduce parameter-estimation error under a mean trial budget~\cite{medin2019beyond}.

Task information also guides measurement and termination. Chen and Perona apply sequential probability-ratio testing to class probabilities learned from photon-count streams~\cite{chen2016vision}. Moodley et al. use classifier confidence on partial quantum ghost images to identify an early-stopping point in the measurement sequence~\cite{moodley2023time}. Belmekki et al. guide multispectral LiDAR sampling locations and acquisition times toward task-relevant spatial regions, with stopping criteria based on depth-estimate convergence or acquisition limits~\cite{belmekki2022fast}. Saragadam et al. implement classifier-derived spectral projections as programmable optical filters for direct material classification~\cite{saragadam2020programmable}. CLASSES allocates emitted photons across wavelengths to minimize expected disease-score variance and stops by comparing photon-count likelihoods constrained by the fixed classifier's decision boundary.

\section{Discussion and Limitations}
\label{sec:discussion}

\noindent\textbf{Dataset Scope and Annotations:}
The original study trained its classifier using expert-selected infected patches from 4--9 DPI and randomly selected healthy patches~\cite{lacotte2022spatial}. The public images used here do not include these expert patch annotations. Our classifier uses patch-mean spectra with leaf-level labels, so a patch from an infected leaf may contain healthy tissue, diseased tissue, or both. These labels provide less spatially specific supervision than expert patch annotations and may contribute to differences in reported classification performance. Monte Carlo repetitions characterize photon-counting variability but do not increase the number of independent leaves. Future work will consider collecting new hyperspectral data and expert annotations to build a more complete dataset for disease detection and sensing evaluation.

\noindent\textbf{Simulation and Hardware Validation:}
The single-photon observations in this paper are simulated from spectra acquired with a conventional hyperspectral camera. Physical validation will require a multi-color single-photon emitter, a calibrated illumination and collection path, and a single-photon detector with synchronized counting electronics. The counting model excludes ambient background, dark counts, afterpulsing, detector saturation and dead time, and imperfect single-photon preparation. Unrecorded preparation failures or multiphoton emission change the photon-number statistics, and preparation and output-coupling losses reduce the usable photon rate. The prototype will measure the preparation-attempt rate and photon-delivery probability at the emitter output separately from detector efficiency, and assess their effects on reflectance uncertainty, photon allocation, and likelihood-based early stopping. It will also verify the detector recovery and detection-rate conditions required by the counting model.

\noindent\textbf{Wavelength-dependent Throughput $s_\lambda$:}
The evaluation sweeps a common throughput factor $s$ across wavelengths because the proposed system's complete wavelength-dependent response has not been characterized. A physical prototype must calibrate the combined optical transmission, geometric collection, and detector efficiency at the selected wavelengths. These calibrated $s_\lambda$ values can be used directly in Eq.~\eqref{eq:photon_allocation} while retaining its closed-form solution. At a fixed leaf reflectance, Eq.~\eqref{eq:source_variance_ratio} predicts a larger relative variance reduction at higher throughput, so the calibrated response also determines the quantum precision advantage available in the physical system.

\noindent\textbf{Acquisition Optimization:}
CLASSES fixes photon allocation across wavelengths before sensing. A joint policy could use accumulated counts to choose the next wavelength to probe and decide when to stop. Future work will also extend acquisition control to nonlinear classifiers to improve disease discrimination. Their sample-dependent spectral sensitivities can guide measurements, but the allocation may no longer admit a closed-form solution and the classifier-defined hypothesis regions may no longer be convex.

\noindent\textbf{Hardware Timing and Live-leaf Experiments:}
The runtime evaluation combines estimated illumination time with measured receiver processing time under serial execution. End-to-end acquisition also includes wavelength tuning or switching, galvo positioning and settling, and detector synchronization and readout. System initialization and calibration add time before acquisition. The usable photon output rate at each wavelength and the overlap between counting and processing will determine total latency. Prototype measurements will separate these contributions and establish end-to-end time per capture. Live-leaf experiments will evaluate acquisition performance and examine whether illumination changes the spectral features used for disease classification.

\section{Conclusion}
\label{sec:conclusion}
This paper reported a task-oriented single-photon quantum sensing method for plant disease detection. The method includes wavelength-resolved photon counting and photon statistics-based inference, wavelength selection, task-aware photon allocation, and likelihood-based stopping. Photon-counting simulations using measured grapevine downy mildew spectra demonstrate the quantum precision advantage within the complete pipeline, with 16.9--33.0\% lower emitted-photon requirements than classical laser illumination under CLASSES at comparable classification performance. With the single-photon emitter, CLASSES reduces mean photon cost by 39.3--76.1\% relative to the baseline across the evaluated operating points, with modest losses in disease discrimination.

\section*{Acknowledgments}\label{sec:ack}
The authors disclose support for the research of this work from National Science Foundation under grant number 2304118 and 2326746.

\backmatter
\makeatletter
\def\toclevel@subparagraph{1}
\makeatother

\bmhead{Data availability} The hyperspectral images analyzed in this study are publicly available at \url{https://doi.org/10.57745/AV1ETI}~\cite{lacotte2022spatial}. The simulation data are available from the corresponding author on reasonable request.

\bmhead{Code availability} The underlying code for this study is not publicly available but may be made available to qualified researchers on reasonable request from the corresponding author.

\bmhead{Author Contributions} Y.Z co-developed the algorithm, conducted simulations, and wrote the first draft of the manuscript. S.G co-developed the algorithm. J.L defined the research scope and revised the manuscript. H.D offered valuable discussions in shaping the idea and revised the manuscript.

\bmhead{Competing Interests} The authors declare no competing financial or non-financial interests.

\bibliography{main}

\clearpage
\appendix
\input{appendix}

\end{document}

%% file: appendix.tex
\section{Stopping-Threshold Validation}
\label{sec:h_validation}

Table~\ref{tab:h_validation} validates $h=6$ for CLASSES across the reference-AUC sweep and source comparisons. Each row reports the maximum wrong-exit upper confidence bound (UCB) and excess disagreement across the five folds and the indicated settings, using the metrics in Sec.~\ref{sec:parameter_selection}. The reference-AUC sweep contains seven settings at $s=0.5$. Each source--throughput combination includes eight original budget settings and one independently simulated budget selected using the reference AUC of $0.86$. Across these 61 settings, the UCB and excess disagreement remain below $0.05$ and $0.01$, respectively.

\begin{table}[htbp]
\centering
\small
\caption{Validation of $h=6$ for CLASSES. Maxima cover the operating points and five folds within each row.}
\label{tab:h_validation}
\setlength{\tabcolsep}{3pt}
\begin{tabular}{lcrcc}
\toprule
Sweep / source & $s$ & Points & Max. UCB & Max. excess \\
\midrule
Reference AUC & 0.5 & 7 & 0.0126 & 0.0046 \\
Source / laser & 0.5 & 9 & 0.0118 & 0.0040 \\
Source / laser & 0.6 & 9 & 0.0133 & 0.0050 \\
Source / laser & 0.7 & 9 & 0.0132 & 0.0048 \\
Source / SP & 0.5 & 9 & 0.0136 & 0.0052 \\
Source / SP & 0.6 & 9 & 0.0149 & 0.0054 \\
Source / SP & 0.7 & 9 & 0.0127 & 0.0039 \\
\bottomrule
\end{tabular}
\end{table}

\section{Acquisition Configuration}
\label{sec:appendix_acquisition_configuration}

The likelihood margins use a fixed factor $\kappa=0.3$. Within each training split, validation predictions exclude the leaf being scored. The calibrated scores are averaged across captures of each physical leaf. Among correctly classified leaves, $M_+$ is the median positive score for infected leaves and $M_-$ is the median absolute negative score for healthy leaves. These quantities use the normalized classifier-score scale in Sec.~\ref{sec:task}.

\begin{figure}[t]
\centering
\includegraphics[width=\columnwidth]{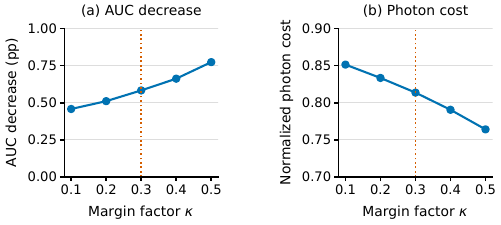}
\caption{Margin-factor sensitivity on training captures. (a) Mean AUC decrease relative to paired fixed-budget acquisition. (b) Mean photon cost normalized by the fixed budget. Dotted lines mark $\kappa=0.3$.}
\label{fig:appendix_kappa}
\end{figure}

The margin-factor analysis follows the training-side protocol in Sec.~\ref{sec:parameter_selection}, with $h=6$ and a checkpoint limit of 256. The paired fixed-budget reference retains the same classifier-informed allocation and budget cap, with early stopping disabled. Fig.~\ref{fig:appendix_kappa} compares $\kappa=0.1$--$0.5$. As $\kappa$ increases, mean normalized photon cost decreases from $0.8513$ to $0.7641$, while the mean AUC decrease relative to paired fixed-budget acquisition grows from $0.46$ to $0.77$ percentage points. We use $\kappa=0.3$, which gives a normalized cost of $0.8136$ and an AUC decrease of $0.58$ percentage points, retaining more disease discrimination than larger margins while using fewer photons than smaller margins. An independently seeded run at this setting gives a normalized cost of $0.8141$ and an AUC decrease of $0.63$ percentage points.

The integer schedule first scales the wavelength fractions so that the smallest wavelength allocation contains at least $R$ photons, then rounds the wavelength counts. The largest-remainder rule divides each count across the $R$ patches, giving at least one photon to every patch--wavelength pair. Fixed multipliers of 2, 2, 4, 4, and 4 scale the base batches in the five folds and set the batch granularity. Each multiplier remains unchanged across allocation strategies, throughput settings, and test budgets within its fold. The nominal budget is rounded upward to a whole number of complete batches. When the checkpoint limit is smaller than the number of batches, the schedule uses geometrically spaced batch indices, rounds them to integers, and removes duplicates. Otherwise, the receiver checks after every batch.

The numerical likelihood solver restricts fitted detection probabilities to $10^{-3}s_\lambda\leq p_{r,\lambda}\leq s_\lambda$, keeping them away from zero. This numerical restriction is separate from the physical domain $0\leq p_{r,\lambda}\leq s_\lambda$ and remains fixed across the experiments.

Table~\ref{tab:selected_wavelengths} lists the retained wavelength sets in the five outer folds.

\begin{table}[htbp]
\centering
\small
\caption{Selected wavelengths in the five outer folds. All wavelengths are in nm.}
\label{tab:selected_wavelengths}
\setlength{\tabcolsep}{4pt}
\renewcommand{\arraystretch}{0.95}
\begin{tabular}{@{}cl@{}}
\toprule
Fold & Selected wavelengths \\
\midrule
1 & 400.28, 707.25, 863.92, 972.84 \\
2 & 408.13, 709.97, 792.08, 972.84 \\
3 & 400.28, 707.25, 800.34, 972.84 \\
4 & 423.86, 709.97, 816.88, 972.84 \\
5 & 400.28, 545.57, 655.69, 715.42, 797.59, 972.84 \\
\bottomrule
\end{tabular}
\end{table}

\section{Runtime Measurement Details}
\label{sec:runtime_details}

The runtime measurements in Sec.~\ref{sec:receiver_runtime} use one CPU thread on an Intel Core Ultra 9 275HX processor, with NumPy 2.3.5 and Numba 0.63.1. Table~\ref{tab:runtime_photon_cost} lists the mean emitted-photon counts and online processing times for CLASSES at the six checkpoint limits and for the baseline on the held-out test captures. Photon savings are calculated from unrounded counts as one minus the ratio of each strategy's mean emitted-photon count to the baseline's. The baseline uses approximately $1.0424\times10^6$ photons per capture, compared with $0.5556\times10^6$ at limit 28 and $0.5247\times10^6$ at limit 512, yielding savings of $46.7\%$ and $49.7\%$. These photon savings are unchanged between the 100~kHz and 10~MHz reference output-rate scenarios because the rates enter only the illumination-time conversion $B/f$.

\begin{table}[htbp]
\centering
\caption{Mean emitted-photon cost and online processing time in the runtime experiment. Savings are relative to the baseline.}
\label{tab:runtime_photon_cost}
\small
\setlength{\tabcolsep}{3pt}
\begin{tabular}{crrr}
\toprule
\shortstack{Checkpoint\\limit} &
\shortstack{Mean photons\\($\times10^6$)} &
\shortstack{Photon\\saving} &
\shortstack{Processing\\time (ms)} \\
\midrule
Baseline & 1.0424 & 0.0\% & 0.0054 \\
28  & 0.5556 & 46.7\% & 7.63 \\
32  & 0.5526 & 47.0\% & 8.66 \\
64  & 0.5409 & 48.1\% & 15.33 \\
128 & 0.5330 & 48.9\% & 26.93 \\
256 & 0.5278 & 49.4\% & 45.83 \\
512 & 0.5247 & 49.7\% & 81.45 \\
\bottomrule
\end{tabular}
\end{table}

\section{Notation}
\label{sec:supp_notation}

Table~\ref{tab:supp_notation} summarizes the notation shared by the measurement model and acquisition method. Spatial indices identify leaf patches within a capture. The scope of the photon budget is specified where it is used.

\begin{table*}[p]
\centering
\small
\caption{Main notation used in photon-counting acquisition.}
\label{tab:supp_notation}
\setlength{\tabcolsep}{6pt}
\renewcommand{\arraystretch}{1.08}
\begin{tabular}{@{}p{0.25\textwidth}p{0.69\textwidth}@{}}
\toprule
Symbol & Meaning \\
\midrule
$r,\ R$ & Leaf-patch index and number of patches in a capture. \\
$\lambda,\ \Lambda^\star$ & Wavelength and retained wavelength set. \\
$\rho_{r,\lambda},\ \widehat\rho_{r,\lambda}$ & Patch reflectance and its photon-counting estimate. \\
$s_\lambda,\ s$ & Wavelength-dependent system throughput from the emitter output to detection, excluding leaf reflectance and source efficiency; $s$ is the common value used across wavelengths in the simulations. \\
$p_{r,\lambda}$ & Signal-detection probability, $p_{r,\lambda}=s_\lambda\rho_{r,\lambda}$. \\
$n_\lambda,\ K_\lambda$ & Emitted-photon number and detected count with the patch index omitted. \\
$n_{r,\lambda},\ K_{r,\lambda}$ & Cumulative emitted-photon number and detected count at a patch--wavelength pair. The emitted resource is exact for the single-photon source and an expected count for classical laser illumination. \\
$w_\lambda,\ b$ & Final classifier weights and threshold-adjusted intercept, expressed on the common normalized score scale. \\
$S,\ \widehat S$ & Disease score from reference reflectances and its measured estimate, with patch or capture scope specified in context. \\
$B,\ B_{\max}$ & $B$ is the photon budget for one patch in the allocation model and the cumulative emitted-photon count across a capture in Algorithm~\ref{alg:classifier_acquisition}; $B_{\max}$ is the capture-level budget cap. \\
$\mathbb{E}$ & Empirical average over the prior reflectance data. \\
$\pi_\lambda^\star$ & Fixed fraction of the photon budget assigned to wavelength $\lambda$. \\
$f,\ t_\lambda,\ T_{\mathrm{illum}}$ & Number of single-photon probes emitted per second at the emitter output, illumination time at one wavelength, and total illumination time. \\
$t$ & Evidence-checkpoint index; superscript $(t)$ denotes cumulative quantities at that checkpoint. \\
$\mathbf p,\ G(\mathbf p)$ & Candidate detection probabilities and the corresponding classifier score. \\
$\mathcal P,\ \mathcal P_+,\ \mathcal P_-$ & Physically admissible probabilities and the infected and healthy parameter regions. \\
$\gamma_+,\ \gamma_-$ & Positive margins defining the two parameter regions. \\
$M_+,\ M_-$ & Class-specific median distances from the calibrated boundary, computed from correctly classified training leaves using leaf-disjoint out-of-fold predictions and expressed in normalized classifier-score units. \\
$\kappa$ & Margin factor, with $\gamma_+=\kappa M_+$ and $\gamma_-=\kappa M_-$. \\
$\ell_t(\mathbf p),\ Z_t,\ h$ & Cumulative log-likelihood, likelihood evidence, and stopping threshold. \\
$\nu,\ \nu_+,\ \nu_-$ & Lagrange multipliers for the total-budget constraint and the two likelihood score constraints. \\
$\mathcal L,\ \mathcal L_+,\ \mathcal L_-$ & Lagrangians for photon allocation and constrained likelihood maximization. \\
$I$ & Maximum number of bracketing and bisection iterations per constrained likelihood fit. \\
$Q$ & Number of evidence checkpoints reached during one capture. \\
\bottomrule
\end{tabular}
\end{table*}